\documentclass[conference,a4paper,10pt]{IEEEtran}

\usepackage[T1]{fontenc}
\usepackage{newtxtext,newtxmath} %
\usepackage{amsmath}
\usepackage{graphicx}
\usepackage{booktabs}
\usepackage{cite}
\usepackage{xcolor}
\usepackage{url}
\usepackage{listings}
\lstdefinelanguage{Lean}{
  morekeywords={theorem,lemma,def,fun,structure,where},
  sensitive=true, morecomment=[l]{--}, morestring=[b]"}
\makeatletter
\def\lst@makecaption#1#2{\vbox{\@makecaption{#1}{#2}\par\vspace{6pt}}}
\makeatother
\usepackage[nolist]{acronym} %

\makeatletter
\renewcommand*\AC@placelabel[1]{%
  \expandafter\ifx\csname AC@\AC@prefix#1\endcsname\AC@used
  \else
    \ifAC@starred\else
      \global\expandafter\let\csname AC@\AC@prefix#1\endcsname\AC@used
    \fi
    \AC@addtoAC@clearlist{#1}%
  \fi}
\makeatother
\usepackage[hidelinks]{hyperref} %
\usepackage[capitalise,noabbrev]{cleveref} %

\begin{document}

\begin{acronym}
  \acro{BDD}{Binary Decision Diagram}
  \acro{PFV}{Polynomial Formal Verification}
  \acro{ITE}{If-Then-Else}
  \acro{RCA}{Ripple Carry Adder}
  \acro{CoSA}{Conditional Sum Adder}
  \acro{CLA}{Carry Lookahead Adder}
  \acro{LLM}{Large Language Model}
\end{acronym}

\title{Machine-Checked Polynomial Formal Verification:\\ Tighter Adder Bounds with AI-Written Lean Proofs}

\author{\IEEEauthorblockN{Luca Müller}
	\IEEEauthorblockA{
		DFKI\\
		Bremen, Germany\\
 		luca.mueller@dfki.de}
 	\and
	\IEEEauthorblockN{Rolf Drechsler}
	\IEEEauthorblockA{
		University of Bremen/DFKI\\
		Bremen, Germany\\
		drechsler@uni-bremen.de}}

\maketitle

\begin{abstract}
Formal verification is a standard part of circuit design, but its runtime is unpredictable
in the general case. \ac{PFV} addresses this problem by proving that the verification of a whole
class of circuits takes polynomial time, e.g., with \acp{BDD}. However, these bounds rest on
long pen-and-paper case analyses over \ac{BDD} sizes, and none of them has been proved by
machine for all input widths.

In this work, we formalize the adder results of previous
\ac{PFV} work in Lean~4 and Mathlib. On a semantic model of \ac{BDD} size and of the
cost of \ac{ITE} calls, we prove exact \ac{BDD} sizes, functional correctness and
polynomial verification cost for the \ac{RCA}, the \ac{CoSA} and the \ac{CLA} over any
prefix network, for every width. A \ac{LLM} agent writes the proofs under human
guidance, and the Lean kernel checks all of them. The formalization yields
tighter upper bounds, $O(n^3)$ instead of $O(n^4)$ for the Kogge--Stone and
Ladner--Fischer networks and a leading constant about $8.5\times$ smaller for the
\ac{CoSA}. It also identifies and closes steps that previously published proofs leave
implicit, such as an XOR operand order on which the degree of the bound depends.
Measurements on CUDD for widths up to 1024 bits are consistent with all proved bounds.
All Lean proofs are made publicly available.
\end{abstract}


\acresetall %

\section{Introduction}\label{sec:intro} %
Formal verification covers the complete behavior of a design, which simulation cannot achieve
for increasingly large circuits. Hence, it has become a standard part of the design flow. Its
runtime, however, is hard to predict~\cite{drechsler2022pfv}. While symbolic methods such as \acp{BDD}~\cite{bryant1986graph} are complete, i.e., they decide
whether a circuit meets its specification, the size of a \ac{BDD} may grow
exponentially, and a tool cannot tell in advance whether a run will finish. Large and complex adder
designs, including AI-generated ones~\cite{drechsler2023aigenerated}, make this problem
pressing.

To combat this, \ac{PFV} proves for a whole class of circuits that verification stays polynomial in the
input width~\cite{drechsler2022pfv}. For adders, PolyAdd~\cite{drechsler2021polyadd}
established such bounds for the \ac{RCA}, the \ac{CoSA} and the \ac{CLA}. Later work
extended them to fast adders~\cite{mahzoon2021fast}, prefix adders~\cite{mahzoon2021prefix}
and AI-generated adders~\cite{drechsler2023aigenerated}. Similar results exist for other
circuit classes, e.g., multipliers, floating-point units and approximate
adders~\cite{mahzoon2024arithmetic,kleinekathoefer2023float,schnieber2022approximate}.

These bounds are pen-and-paper proofs, i.e., long case analyses over \ac{BDD} sizes. Parts
of this work have been automated: pattern-based methods produce human-readable
proofs~\cite{schnieber2025patterns,drechsler2023nextgen}, \acp{LLM} generate readable
proofs~\cite{drechsler2025readable}, and bounds fitted on sampled widths have been checked
with Z3~\cite{mueller2026llm}. However, the guarantee of \ac{PFV} rests on the proofs of these bounds,
and none of them has been machine-checked for every bitwidth~$n$ so far.

In this work, we bridge this gap for adders by formalizing the \ac{PFV} results of previous
work~\cite{drechsler2021polyadd,mahzoon2021fast,mahzoon2021prefix,drechsler2023aigenerated}
in Lean~4 and Mathlib~\cite{demoura2021lean4,mathlib2020}, on a model of \ac{BDD} size and
\ac{ITE} cost. An \ac{LLM} agent writes the proofs under human guidance, and the
Lean kernel checks them. Doing so yields tighter bounds and exposes where the published proofs leave
steps implicit. In summary, we make the following contributions:
\begin{itemize}
\item We introduce a Lean~4 model of \ac{BDD} size and \ac{ITE} cost, with which we
  prove exact \ac{BDD} sizes, polynomial verification cost and functional correctness of
  the \ac{RCA}, the \ac{CoSA} and the \ac{CLA} for all bitwidths.
\item We show tighter upper bounds for several adders, e.g., $O(n^3)$ instead of $O(n^4)$
  for the Kogge--Stone and Ladner--Fischer networks, and a bound for any prefix network in
  terms of its number of operators.
\item We identify and close steps that the published proofs leave implicit: an XOR
  operand order on which the degree of the bound depends, and several intermediate sizes.
\end{itemize}
Moreover, measurements on CUDD up to $n = 1024$ are consistent with all proved bounds, and
we report the division of labor between the authors and the \ac{LLM} agent
(see \cref{sec:disc-llm}). All Lean proofs are made publicly
available.\footnote{\url{https://github.com/lucamu/pfv-adders-lean}}

The remainder of this paper is structured as follows. \Cref{sec:background} introduces
\ac{BDD}-based verification, \ac{PFV} and Lean to keep this work self-contained, and
\cref{sec:related} reviews related work. \Cref{sec:model} presents the formal model of
\ac{BDD} size and verification cost, and \cref{sec:adders} the machine-checked bounds for
the adders. \Cref{sec:findings} reports what the formalization reveals about the published
proofs. \Cref{sec:eval} evaluates the bounds on two \ac{BDD} packages, \cref{sec:discussion}
discusses the role of the \ac{LLM} agent and threats to validity, and
\cref{sec:conclusion} concludes the paper.

\section{Background}\label{sec:background} %
\subsection{BDD-Based Formal Verification}\label{sec:bg-bdd}
We consider Boolean functions $f, g, h$ over the variables $x_0, x_1, x_2, \dots$ in the
fixed order $x_0 < x_1 < x_2 < \dots$ and write $\wedge$,
$\vee$, $\oplus$ and $\bar f$ for conjunction, disjunction, exclusive or and negation. The
cofactors $f|_{x=0}$ and $f|_{x=1}$ fix the variable~$x$ to a constant. A \ac{BDD} represents a Boolean
function as a directed acyclic graph, in which every internal node tests one variable and
the two terminals are the constants~0 and~1~\cite{bryant1986graph}. An ordered \ac{BDD} tests
the variables along every path in the fixed order, and a reduced one shares equal subgraphs
and skips redundant tests. The two edges of a node that tests~$x$ and represents~$f$ lead to
the \acp{BDD} of the cofactors $f|_{x=0}$ and $f|_{x=1}$, since
$f = (\bar x \wedge f|_{x=0}) \vee (x \wedge f|_{x=1})$. Reduced, ordered \acp{BDD} are canonical for a fixed variable order~\cite{bryant1986graph}. We assume both
properties from here on and simply call them \acp{BDD}. The size $|f|$ is the number of
internal nodes of the \ac{BDD} of~$f$, i.e., terminals are excluded;
\cref{sec:model-cost} adds them where the cost model needs them.

The \ac{ITE} operation is $\mathrm{ite}(f,g,h) = (f \wedge g) \vee (\bar f \wedge h)$. It
expresses every binary Boolean operation, and \ac{BDD} packages commonly implement their
operations with it~\cite{brace1990efficient}. Every gate is thus one \ac{ITE} call, e.g., XOR is $\mathrm{ite}(f, \bar g, g)$. Note that the order of
the operands matters, as \cref{sec:findings-gaps} shows. With a unique table and a computed
table, one call costs $O(|f|\cdot|g|\cdot|h|)$~\cite{brace1990efficient}.

Symbolic simulation builds one \ac{BDD} per signal and processes the gates in topological
order. Its cost has two measures. The time $\mathrm{cost}(C)$ of a circuit~$C$ is the sum of
the \ac{ITE} costs over all its gates. The memory is the peak number of live nodes. Since each
step of an \ac{ITE} call creates at most one node, the memory is bounded by the time. For further insight on \acp{BDD}, the reader is referred to~\cite{wegener2000branching}.

\subsection{Polynomial Formal Verification of Adder Circuits}\label{sec:bg-pfv}
\ac{PFV} proves that the time and memory of verification are polynomial in the width~$n$
for a whole class of circuits~\cite{drechsler2022pfv}. Since the memory is bounded by the
time, it suffices to bound $\mathrm{cost}(C)$. To this end, a proof bounds the size of every
signal, not only of the outputs, and then sums the \ac{ITE} costs.

An adder has the inputs $a_i, b_i$ for $0 \le i < n$ and a carry-in $c_{\mathrm{in}}$. Its
outputs are the sum bits $s_i$ and the carry bits $c_i$. As in~\cite{drechsler2021polyadd}, we use
the interleaved order $c_{\mathrm{in}}, a_0, b_0, a_1, b_1, \dots$ of the $2n+1$ variables.
The \ac{RCA} is a chain of full adders. The \ac{CoSA} computes the sums of both carry-in
cases recursively and selects between them with multiplexers; it is defined for
$n = 2^k$~\cite{sklansky1960conditional}. The \ac{CLA} computes the generate signals
$g_i = a_i \wedge b_i$ and the propagate signals $p_i = a_i \oplus b_i$. A prefix network
combines them into the pairs $(G,P)[i{:}j]$ of bit spans with $m$ applications of the prefix
operator~$\circ$, which takes an upper operand $(G_u, P_u)$ and a lower operand
$(G_l, P_l)$. We consider the serial network, Kogge--Stone~\cite{kogge1973parallel},
Brent--Kung~\cite{brent1982regular} and the Ladner--Fischer networks
$\mathrm{LF}_r$~\cite{ladner1980prefix}. The network $\mathrm{LF}_0$ has $\log_2 n$ levels of
$n/2$ operators. It is the Ladner--Fischer network of~\cite{mahzoon2021prefix} and is often
called Sklansky's network~\cite{sklansky1960conditional}. The network $\mathrm{LF}_r$ adds
$r$ Brent--Kung levels around it.

The author of~\cite{drechsler2021polyadd} shows that the verification cost of all three adders
is polynomial.
Later work bounds the \ac{CoSA}~\cite{mahzoon2021fast}, the serial, $\mathrm{LF}_0$ and
Kogge--Stone networks on a circuit without carry-in~\cite{mahzoon2021prefix}, and any
prefix network~\cite{drechsler2023aigenerated}. We prove all of these claims and improve
several of them (see \cref{sec:adders,sec:findings}).

\subsection{Lean and Mathlib}\label{sec:bg-lean}
Lean~4~\cite{demoura2021lean4} is an interactive theorem prover, and
Mathlib~\cite{mathlib2020} is its library of formalized mathematics. Every proof elaborates
to a term that a small kernel checks. Tactics and any aid used to write a proof are
therefore outside the trusted base. What remains to be trusted is the kernel and Lean's
three standard axioms; our development contains no unproved goal (\texttt{sorry}) and no
custom axioms. The \ac{ITE} cost bound, however, is a hypothesis of the cost theorems
(see \cref{sec:model-cost}). Writing Lean proofs is increasingly automated with \ac{LLM} agents,
recently even for research mathematics such as the Riemann
hypothesis~\cite{alpoge2026remark,leanfro2026riemann}.

\section{Related Work}\label{sec:related} %
\ac{BDD} packages and their operations have been verified in Coq~\cite{verma2000coq},
Isabelle~\cite{michaelis2016robdd} and Lean~4~\cite{yaron2025leanbdd}, where the Lean work
proves canonicity and minimality. Alternatively, \ac{BDD} operations can emit checkable
proofs of their results~\cite{bryant2021extended}. All of these works verify what a
\ac{BDD} computes, but none bounds its size or the cost of building it for a class of
circuits. To the best of our knowledge, this work gives the first machine-checked size and
cost bounds for the \ac{BDD}-based verification of a circuit class.

The correctness of adders has been proved in RRL~\cite{kapur1998adder},
ACL2~\cite{russinoff2019fp} and, for carry-lookahead and prefix adders, in
Coq~\cite{wang2014coq}. More recently, Lean~4 has been applied to hardware, mostly driven by
\acp{LLM}, to prove the behavior of RTL designs, such as specification compliance and
invariants~\cite{lyu2026rtl2lean,yang2026circuitprover}. We prove correctness as well
(see \cref{sec:adders}), but the new part is the cost of verifying the circuit, which none of
these works formalizes.

Finally, \ac{LLM} agents have formalized whole research papers in
Lean~\cite{bai2026paper2lean}. The authors of~\cite{ilin2026sorries} find that faithful
statements and definitions, not open proof goals, are the hard part, which agrees with our
experience (see \cref{sec:disc-llm}). These works study the agent, whereas we use one as a
tool and report the result.

\section{Formal Model}\label{sec:model} %
\subsection{Semantic BDD Size}\label{sec:model-size}
We define the size of a \ac{BDD} semantically, from the Boolean function it represents. A
Boolean function is an ordinary Lean function over the variables $x_0, x_1, \dots$ in index
order. Since reduced \acp{BDD} are canonical, the size is determined by the function alone.
Proofs can thus reason about functions instead of pointers, unique tables or reduction, and
we never need to build \acp{BDD} as pointer structures. The size matters for every
intermediate signal, not only for the outputs: all adders of the same width compute the same
outputs and thus have the same output \acp{BDD}, so they differ only in the sizes of their
intermediate \acp{BDD}.

Formally, let $f|_\rho$ be $f$ with $x_0, \dots, x_{i-1}$ fixed by an assignment~$\rho$,
which generalizes the cofactors of \cref{sec:bg-bdd}. The width $w_i(f)$ is the number of
distinct $f|_\rho$ that depend on~$x_i$, and $|f| = \sum_i w_i(f)$. By canonicity, these
subfunctions are exactly the nodes labeled~$x_i$ of the minimal, i.e., the reduced,
\ac{BDD}~\cite[Thm.~1]{sieling1993nc}.

By definition, $w_i(f)$ counts the distinct $f|_\rho$ over all $2^i$ assignments~$\rho$ of
$x_0, \dots, x_{i-1}$, so counting them directly compares exponentially many functions.
Often, however, $f|_\rho$ depends on~$\rho$ only through a small summary
$\sigma(\rho) \in T$, i.e., what the variables read so far must remember. In this case, the $2^i$
cofactors collapse to at most $|T|$ distinct ones, and only those that depend on~$x_i$ are
represented as \ac{BDD} nodes. The state-counting lemma in \cref{lst:states} states this: $w_i(f)$ is at most the
number of states whose function depends on~$x_i$. Equality holds if these states are
reachable and give distinct functions, which yields exact sizes. In \cref{lst:states},
\texttt{cofactor f i $\rho$} is $f|_\rho$, \texttt{width} is $w_i$ and \texttt{size} is
$|\cdot|$.

A size proof thus takes three steps: choose the state, show that it determines the
cofactor (hypothesis \texttt{hf}), and count the states that depend on~$x_i$. For example,
for a sum or carry bit in the interleaved order, only the incoming carry matters once the
low bits are fixed. The state is then one carry bit, there are few nodes per level, and the
size grows linearly.

Finally, if every variable of~$f$ precedes every variable of~$g$, then
$|f \wedge g| \le |f| + |g|$, since the \ac{BDD} of~$g$ hangs below the 1-terminal of~$f$.
We refer to this bound as the ordered conjunction lemma.

\begin{lstlisting}[float=t, label=lst:states, caption={Semantic \ac{BDD} size and the
  state-counting lemma in Lean (upper bound; the exact version adds reachability and
  injectivity).}]
def width (f : BoolFun m) (i : Fin m) : Nat :=
  ((cofactors f i).filter (DependsOn $\cdot$ i)).card
def size (f : BoolFun m) : Nat := $\sum$ i, width f i

theorem width_le_of_states (f : BoolFun m) (i : Fin m)
    (T : Finset S) ($\sigma$ : (Fin m $\to$ Bool) $\to$ S)
    (F : S $\to$ BoolFun m) (h$\sigma$ : $\forall$ $\rho$, $\sigma$ $\rho$ $\in$ T)
    (hf : $\forall$ $\rho$, cofactor f i $\rho$ = F ($\sigma$ $\rho$)) :
    width f i $\le$ (T.filter fun s => DependsOn (F s) i).card
\end{lstlisting}

\subsection{Cost Model}\label{sec:model-cost}
We assume that one \ac{ITE} call costs at most $K\,\|f\|\cdot\|g\|\cdot\|h\|$ for a constant~$K$
of the \ac{BDD} package, with $\|f\| = |f| + 2$, i.e., with the two terminals counted, which is the bound
of~\cite{brace1990efficient}. This bound is not proved but assumed, following the common
literature~\cite{brace1990efficient,drechsler2021polyadd,mahzoon2021prefix}, and it is a
hypothesis of every cost theorem. We explicitly count the terminals, since with internal nodes only, the bound would be~$0$ for a
constant argument. The papers~\cite{mahzoon2021prefix,drechsler2023aigenerated} also count
them, but leave constant arguments out of the product. In their bounds, the terminals could
thus be dropped by subtracting~2 from each factor, which changes only lower-order terms.

A gate is one \ac{ITE} call with a fixed operand order, e.g., XOR $= \mathrm{ite}(f, \bar g,
g)$ counts $g$ twice. A circuit is a list of gates in topological order, and
$\mathrm{cost}(C)$ is the sum over its gates. Hence,
$\mathrm{cost}(C) \le K \sum_{\text{gates}} \|f\|\cdot\|g\|\cdot\|h\|$, where we call the product
$\|f\|\cdot\|g\|\cdot\|h\|$ the weight of a call. For $O(\cdot)$ statements, one~$K$ serves every
number of variables, and the asymptotic theorems use the $O$ of Mathlib (\texttt{IsBigO}).

This is the model of the published bounds up to constant factors, which leave degrees
unchanged. Comparisons with the published bounds thus stay within one model.

\section{Machine-Checked Bounds for Adders}\label{sec:adders} %
For each adder, we state only its construction in the formal model, i.e., its list of gates
over the variable order $c_{\mathrm{in}}, a_0, b_0, a_1, b_1, \dots$. The sizes, the costs and
their closed forms are then derived in Lean. In addition, we prove that every construction
computes
$a + b + c_{\mathrm{in}}$ for all~$n$, so the size and cost theorems are about the right
circuits. \Cref{tab:results} collects the results.

\begin{table*}[t]
\caption{Published and machine-checked bounds. \cite{drechsler2021polyadd,mahzoon2021fast}
  analyze the circuits with carry-in, \cite{mahzoon2021prefix,drechsler2023aigenerated} the
  \ac{CLA} without; the published sizes are converted to internal nodes.}
\label{tab:results}
\centering
\footnotesize
\begin{tabular}{@{}llll@{}}
\toprule
Circuit or signal & Published & Ours, with $c_{\mathrm{in}}$ & Ours, without $c_{\mathrm{in}}$ \\
\midrule
\multicolumn{4}{@{}l}{\textit{\ac{BDD} size in internal nodes (published: upper bound; ours: exact)}} \\
Sum bit $s_i$ & $3i+5$~\cite{drechsler2021polyadd} & $3i+5$ & $3i+3$ \\
Carry bit $c_i$ & $3i+4$~\cite{drechsler2021polyadd} & $3i+4$ & $3i+2$ \\
Propagate $p_{j,i}$ & $3(j-i+1)$~\cite{drechsler2021polyadd} & $3(j-i+1)$ & $3(j-i+1)$ \\
Generate $g_{j,i}$ & $3(j-i)+2$~\cite{drechsler2021polyadd} & $3(j-i)+2$ & $3(j-i)+2$ \\
\midrule
\multicolumn{4}{@{}l}{\textit{Verification cost in units of $K$ (upper bounds)}} \\
\ac{RCA} & $O(n^2)$~\cite{mahzoon2021fast} & $61.5\,n^2 + O(n)$ & $61.5\,n^2 + O(n)$ \\
\ac{CoSA} & $11.0\,n^4 + O(n^3)$~\cite{mahzoon2021fast} & $1.29\,n^4 + O(n^3)$ & $0.69\,n^4 + O(n^3)$ \\
\ac{CLA}, any, $m$ nodes & $O(n^4)$~\cite{drechsler2023aigenerated} & $O((n+m)\,n^2)$ & $O((n+m)\,n^2)$ \\
\ac{CLA}, serial & $O(n^2)$~\cite{mahzoon2021prefix} & $6\,n^3 + O(n^2)$ & $80\,n^2 + O(n)$ \\
\ac{CLA}, Brent--Kung & -- & $6\,n^3 + O(n^2\log n)$ & $13.5\,n^2\log_2 n + O(n^2)$ \\
\ac{CLA}, $\mathrm{LF}_0$ & $0.64\,n^4 + O(n^3)$~\cite{mahzoon2021prefix} & $11.5\,n^3 + O(n^2)$ & $5.5\,n^3 + O(n^2)$ \\
\ac{CLA}, $\mathrm{LF}_r$, $r \ge 1$ & -- & $(6 + 5.5/2^r)\,n^3 + O(n^2\log n)$ & $(5.5/2^r)\,n^3 + O(n^2\log n)$ \\
\ac{CLA}, Kogge--Stone & $1.16\,n^4 + O(n^3)$~\cite{mahzoon2021prefix} & $15.9\,n^3 + O(n^2)$ & $9.9\,n^3 + O(n^2)$ \\
\bottomrule
\end{tabular}
\end{table*}

\subsection{Exact BDD Sizes}\label{sec:adders-size}
The sum and carry bits have the exact sizes $|s_i| = 3i+5$ and $|c_i| = 3i+4$. With the two
terminals, these are the bounds $3i+7$ and $3i+6$ of~\cite{drechsler2021polyadd}, which are
therefore tight. Likewise, $|p_{j,i}| = 3(j-i+1)$ and $|g_{j,i}| = 3(j-i)+2$, as stated in
the lemma of~\cite{drechsler2021polyadd}, and this holds also for $j = i$. Without carry-in,
$|s_i| = 3i+3$ and $|c_i| = 3i+2$, while $p$ and $g$ do not read $c_{\mathrm{in}}$.

One lemma gives the size of the sum and the carry of any bit range, with a carry-in that is
either a variable or a constant. The constant case is what the \ac{CoSA} needs. The proof
applies the state-counting lemma of \cref{sec:model-size} with the incoming carry as the
state, and reachability and injectivity give equality rather than only an upper bound.

Finally, $|P_u \wedge G_l| \le |P_u| + |G_l|$ by the ordered conjunction lemma of
\cref{sec:model-size}, since $P_u$ reads only bits above those of~$G_l$.
\Cref{sec:adders-cla} relies on this bound.

\subsection{Ripple-Carry and Conditional-Sum Adders}\label{sec:adders-rca}
The \ac{RCA} has $6n$ gates. Each gate has at most one operand whose size grows with~$n$, so
its cost is linear, and the total cost is at most $450\,n^2$. From the exact operand sizes,
we obtain $61.5\,n^2 + O(n)$. The author of~\cite{drechsler2021polyadd} shows that the
cost is polynomial, and~\cite{mahzoon2021fast} reports quadratic cost,
supported by a fitted curve. In our circuit, the carry is the first XOR argument;
\cref{sec:findings-gaps} explains why this matters.

For the \ac{CoSA} with $n = 2^k$, every internal signal is the sum or the carry of a bit
range with a constant carry-in, so \cref{sec:adders-size} gives its size. The argument
of~\cite{drechsler2021polyadd} yields $O(n^4\log n)$, and summing the levels as a geometric
series yields $O(n^4)$. From the exact sizes, we obtain $1.29\,n^4 + O(n^3)$, against
$11.0\,n^4 + O(n^3)$ in~\cite{mahzoon2021fast}: the same degree, with a leading constant
about $8.5\times$ smaller. The degree stays~4 because the top multiplexer has three
operands of linear size.

Without carry-in, the \ac{RCA} keeps its leading constant. The \ac{CoSA} needs only the case
$c = 0$ for the lowest block of each level and no multiplexers on $c_{\mathrm{in}}$, which
gives $0.69\,n^4 + O(n^3)$.

\subsection{Carry-Lookahead Adders over Any Prefix Network}\label{sec:adders-cla}
The network of a \ac{CLA} is an arbitrary list of prefix nodes~$\circ$. Each node computes
the pair $(G, P)$ of an interval of bits, so \cref{sec:adders-size} gives its size. The key
step is that $\circ$ consists of two \ac{ITE} calls,
$G = \mathrm{ite}(G_u, 1, \mathrm{ite}(P_u, G_l, 0))$, whose inner result has linear size by
\cref{sec:adders-size}. Hence, a node that joins $x$ upper and $y$ lower bits has the weight
$18x^2 + 54xy + 30x + 30y + 14$, summed over its calls, which is quadratic rather than
cubic.

For every network, we prove
$\mathrm{cost} \le K\,(6n^3 + 68n^2 + 134n + \sum_{\text{nodes}} \text{weight})$. With the
uniform operand size, this bound gives $O((n+m)\,n^2)$ for $m$ nodes. We instantiate it for
the serial, Brent--Kung, Kogge--Stone and all $\mathrm{LF}_r$ networks, and we prove each of
them complete and hence correct. For the serial and Kogge--Stone networks, this holds for
every~$n$, for the others for $n = 2^k$. Summing the node weights per network gives the leading constants of
\cref{tab:results}, all of them $O(n^3)$.

The $6n^3$ term stems from the output stage of the circuit of~\cite{drechsler2021polyadd}, not from the network.
This stage computes the carries $c_i = G_{i,0} + P_{i,0}\,c_{\mathrm{in}}$. The sum gates put
the carry first, as in the \ac{RCA}, and add only $O(n^2)$ (see \cref{sec:findings-factor}).

The circuit of~\cite{mahzoon2021prefix} has no carry-in, and its output stage costs
$38n^2$. On this circuit, any network of $m$ nodes costs $O((n+m)\,n^2)$, against $O(n^4)$
in~\cite{drechsler2023aigenerated}, which counts up to $n^2$ nodes. The two bounds thus agree
for $m = n^2$. The serial network costs at most $80n^2 + 171n$, consistent with the
published $O(n^2)$, and Brent--Kung costs $O(n^2\log n)$. The bounds for $\mathrm{LF}_0$ and
Kogge--Stone are $5.5\,n^3$ and $9.9\,n^3$, against $0.64\,n^4$ and $1.16\,n^4$. For
$\mathrm{LF}_r$, the bound $(5.5/2^r)\,n^3$ is the network part of the bound with carry-in.

\section{Findings from the Formalization}\label{sec:findings} %
\subsection{Where the Published Bounds Lose a Factor of n}\label{sec:findings-factor}
Eq.~(21) of~\cite{mahzoon2021prefix} bounds the cost of a prefix node
$G = \mathrm{ite}(G_u, 1, \mathrm{ite}(P_u, G_l, 0))$ by the single product
$|G_u|\cdot|P_u|\cdot|G_l|$, i.e., it bounds the inner result by $|P_u|\cdot|G_l|$. This bound is
valid but loose, and it makes the cost of each node cubic. Summed over $\mathrm{LF}_0$ and
Kogge--Stone, it gives $0.64\,n^4$ and $1.16\,n^4$.

A \ac{BDD} package, however, computes the inner result $t = \mathrm{ite}(P_u, G_l, 0)$
first. The ordered conjunction lemma (see \cref{sec:adders-size}) gives
$|t| \le |P_u| + |G_l|$, so the cost of each node is quadratic. Eq.~(13)
of~\cite{drechsler2023aigenerated} already bounds the node this way and
attributes the size to~\cite{mahzoon2021prefix}, whose Eq.~(28) is the cubic product. Our
contribution here is the mechanical proof.

However, the split alone does not gain the factor of~$n$. The authors
of~\cite{drechsler2023aigenerated} count up to $n^2$ nodes at the worst-case operand size,
which gives $O(n^4)$, and our bound $O((n+m)\,n^2)$ for any network agrees with it at
$m = n^2$. The factor of~$n$ is gained only by summing the actual node weights per network,
which gives $O(n^3)$ for Kogge--Stone and every $\mathrm{LF}_r$.

With carry-in, every network in the circuit of~\cite{drechsler2021polyadd} pays $6n^3$ for the carries
$c_i = G_{i,0} + P_{i,0}\,c_{\mathrm{in}}$, since these OR gates have two operands of linear
size. The sum gates add only $O(n^2)$. The circuit of~\cite{mahzoon2021prefix} has no such
term. Its output stage costs $38n^2$, so the network decides the degree: the serial network
costs $80n^2 + O(n)$, consistent with the published $O(n^2)$, and Brent--Kung costs
$O(n^2\log n)$.

\subsection{Implicit Steps in the Pen-and-Paper Proofs}\label{sec:findings-gaps}
The pen-and-paper proofs leave the following steps implicit, as is common at this level
of detail. Lean accepts no implicit step, so the formalization had to make each of them explicit.

\textit{XOR operand order.} XOR $= \mathrm{ite}(f, \bar g, g)$ counts $g$ twice.
In~\cite{drechsler2021polyadd}, the sum is written as $a_i \oplus b_i \oplus c_{i-1}$, and
no operand order is fixed. With the carry first, the bound for the \ac{RCA} is $O(n^2)$;
with the carry second, it is $O(n^3)$. The same circuit thus has bounds of different
degrees. We fix the carry as the first operand in every adder, and all our bounds hold for
this order.

\textit{Degree of the bound.} The author of~\cite{drechsler2021polyadd} shows in Remark~1
that all three adders are polynomial. The authors
of~\cite{drechsler2022pfv, mahzoon2021fast} report quadratic cost for the \ac{RCA}, supported by
a fitted curve. No published bound gives a constant for the \ac{RCA}. We prove the degree together with the
constant, $61.5\,n^2 + O(n)$ (see \cref{sec:adders-rca}).

\textit{Intermediate sizes.} For the \ac{CoSA}, \cite{drechsler2021polyadd} states
that ``the carry inputs have to be set to 0 and 1'', and \cite{mahzoon2021fast} applies
the sum and carry sizes to the signals of the sub-blocks. Both need the case of a constant
carry-in, which we prove (see \cref{sec:adders-size}). For the \ac{CLA},
\cite{drechsler2021polyadd} bounds $g$ and $p$ but not the product $g \cdot p$ inside the
prefix operator, and \cite{drechsler2023aigenerated} states $|P_u \wedge G_l| = 3a+3b+4$ for
blocks of $a$ and $b$ bits. We prove both with the ordered conjunction
lemma.

\textit{Conventions.} The author of~\cite{drechsler2021polyadd} counts terminals in
Theorem~1 but not in Lemma~1. Like the constant arguments that
\cite{mahzoon2021prefix,drechsler2023aigenerated} leave out (see \cref{sec:model-cost}), this
changes constants, not degrees. Our model fixes one convention for all adders, so that all
our bounds are comparable.

\section{Evaluation}\label{sec:eval} %
\begin{figure}[t]
\centering
\includegraphics[width=\columnwidth]{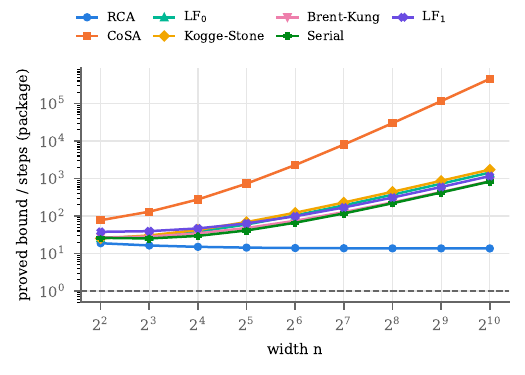}
\caption{Best bound proved in Lean, with $K = 1$, divided by the steps of the reference
  package, for the seven adders with $c_{\mathrm{in}}$ and $n = 4$ to $1024$. The dashed line
  marks~1, so every curve above it is a bound that holds.}
\label{fig:eval}
\end{figure}
We evaluate the bounds on the fourteen adders of \cref{sec:adders}, i.e., the \ac{RCA}, the
\ac{CoSA} and the \ac{CLA} over the serial, $\mathrm{LF}_0$, $\mathrm{LF}_1$, Kogge--Stone and
Brent--Kung networks, each with and without $c_{\mathrm{in}}$. They are built from the same
gate lists as in Lean, for $n = 4, 8, \dots, 1024$. We use two packages, both with a fixed
variable order and without reordering. The first is a reference package of our own that
records the weight $\|f\|\cdot\|g\|\cdot\|h\|$ of every \ac{ITE} call. The second is
CUDD~3.0.0~\cite{somenzi2015cudd}, accessed from Python through \texttt{dd}~0.6.0. We measure cost in
steps, i.e., recursive calls with non-terminal arguments that miss the computed table. All
results stem from one deterministic, single-threaded run in Python~3.12.3 on an AMD
Ryzen~7 PRO 5850U with 32\,GB of RAM.

\subsection{Tightness of the Proved Bounds}\label{sec:eval-tight}
At $n = 1024$, the closed forms of \cref{sec:adders} exceed the exact cost in the model,
i.e., the sum of the weights recorded by the reference package, by at most 1.0\% with
$c_{\mathrm{in}}$ ($\mathrm{LF}_1$) and 3.3\% without (Brent--Kung). Summing the node weights
thus loses almost nothing.

\Cref{fig:eval} shows the ratio of each proved bound, with $K = 1$, to the steps of the
reference package for all adders with $c_{\mathrm{in}}$. With $K = 1$, one unit of cost is one step. This choice assumes that every
step takes constant time, i.e., that the lookups in the unique table and in the computed
table take constant expected time, as they do with hashing. The steps grow about quadratically for every adder: between $n = 512$ and
$n = 1024$, the slope in a log-log plot lies between 1.99 and 2.01. Every bound lies above
the steps by a factor of at least~13. This ratio stays constant for the \ac{RCA} (13.7), grows about linearly for the \acp{CLA} with
$c_{\mathrm{in}}$ (830 to 1730 at $n = 1024$), and about quadratically for the \ac{CoSA}.
Without carry-in, the ratio stays constant for the serial network (13.4) and nearly so for
Brent--Kung (34 at $n = 1024$), the two networks with bounds below $n^3$. It grows about
linearly for $\mathrm{LF}_0$, $\mathrm{LF}_1$ and Kogge--Stone. The slack thus lies in the
per-call product $\|f\|\cdot\|g\|\cdot\|h\|$ of the cost model, not in our summation
(see \cref{sec:disc-threats}).

\subsection{Validation on CUDD}\label{sec:eval-cudd}
CUDD builds the same output \acp{BDD} as the reference package, node for node once
complement edges are unfolded, with the exact sizes of \cref{sec:adders-size} in both
packages. Over the steps of CUDD, the bounds behave as over those of the reference package.
CUDD needs at most as many steps as the reference package, between 1.0 and 1.3 times fewer,
and 2.0 times fewer for the \ac{CoSA}. A likely reason for the latter is that the persistent
computed table of CUDD reuses the repeated subproblems of the \ac{CoSA}, while the reference
package starts every gate with an empty one. The steps of both packages grow about
quadratically.

\section{Discussion}\label{sec:discussion} %
\subsection{Role of the LLM Agent}\label{sec:disc-llm}
The authors fixed every statement and convention, i.e., the semantic \ac{BDD} model, the
counting of terminals, the cost model and one~$K$ for all widths. The agent, Claude Code
with Claude Opus~5.5 throughout, wrote the proofs and searched Mathlib. The Lean kernel
checks every proof, without \texttt{sorry} and with the standard axioms only. Hence, an
error of the agent can survive in a statement, but not in a proof. The statements are
therefore collected in one index file, each next to the published claim it states. They are
short enough to review. In addition, a tracing tactic prints the main proofs step
by step, each step with the goals it leaves and a note on what it does in terms of the
proof, in the spirit of the human-readable proofs asked for in~\cite{drechsler2025readable}.
The development comprises about 5200 lines of Lean.

\subsection{Threats to Validity}\label{sec:disc-threats}
\textit{Assumed cost model.} The per-call bound $K\,\|f\|\cdot\|g\|\cdot\|h\|$ is assumed, as
in~\cite{drechsler2021polyadd,mahzoon2021fast,mahzoon2021prefix,drechsler2023aigenerated},
and not proved for a real package. Since our improvements hold within the same model, the
comparison with the published bounds is fair.

\textit{Semantic model.} Our \acp{BDD} are reduced ordered \acp{BDD} viewed as functions,
not the data structures of a package. CUDD, however, builds the same \acp{BDD}
(see \cref{sec:eval-cudd}). Linking the model to a verified package is left for future work.

\textit{Upper bounds only.} The bounds are tight for the cost model (see \cref{sec:eval-tight}),
but the steps of CUDD lie about a factor of~$n$ below them, 830 to 2190 times for the
\acp{CLA} with $c_{\mathrm{in}}$ at $n = 1024$. The per-call product is thus loose for a real
package, and so are the published bounds, which are loose but still valid.

\textit{Restricted widths.} The \ac{CoSA}, Brent--Kung and every $\mathrm{LF}_r$ are proved
for $n = 2^k$ only.

\section{Conclusion}\label{sec:conclusion} %
In this work, we formalized the adder results
of~\cite{drechsler2021polyadd,mahzoon2021fast,mahzoon2021prefix,drechsler2023aigenerated} in
Lean~4, making the proofs publicly available, with an \ac{LLM} agent writing the proofs and the Lean kernel checking them. Under
the per-call \ac{ITE} cost model, we proved exact \ac{BDD} sizes, functional correctness and
polynomial verification cost for all bitwidths~$n$. The formalization gave tighter upper bounds,
$O(n^3)$ instead of $O(n^4)$ for Kogge--Stone and every $\mathrm{LF}_r$, and made explicit
the steps that the published proofs leave implicit, namely the XOR operand order and several
intermediate sizes. Measurements on CUDD up to $n = 1024$ bits are consistent with every proved bound.

Future work may connect the semantic model to a verified \ac{BDD} package in Lean, so that
the cost model is proved instead of assumed. Further
\ac{PFV} results, e.g., for multipliers, could be formalized with the same workflow.

\section*{Acknowledgment}
This work was supported by the German Research Foundation (DFG) within the
Reinhart Koselleck Project \textit{PolyVer} (DR 287/36-1) and by the
German Federal Ministry of Research, Technology and Space (BMFTR) with project \textit{ExaVerse} (grant number 01IW25003).
Claude Opus~5.5 wrote the Lean proofs (see \cref{sec:disc-llm}) and evaluation code, and
assisted in creating \cref{fig:eval} and \cref{tab:results} and in writing text in all sections.

\bibliographystyle{IEEEtran}
\bibliography{refs}

\begin{thebibliography}{10}
\providecommand{\url}[1]{#1}
\csname url@samestyle\endcsname
\providecommand{\newblock}{\relax}
\providecommand{\bibinfo}[2]{#2}
\providecommand{\BIBentrySTDinterwordspacing}{\spaceskip=0pt\relax}
\providecommand{\BIBentryALTinterwordstretchfactor}{4}
\providecommand{\BIBentryALTinterwordspacing}{\spaceskip=\fontdimen2\font plus
\BIBentryALTinterwordstretchfactor\fontdimen3\font minus
  \fontdimen4\font\relax}
\providecommand{\BIBforeignlanguage}[2]{{%
\expandafter\ifx\csname l@#1\endcsname\relax
\typeout{** WARNING: IEEEtran.bst: No hyphenation pattern has been}%
\typeout{** loaded for the language `#1'. Using the pattern for}%
\typeout{** the default language instead.}%
\else
\language=\csname l@#1\endcsname
\fi
#2}}
\providecommand{\BIBdecl}{\relax}
\BIBdecl

\bibitem{drechsler2022pfv}
R.~Drechsler and A.~Mahzoon, ``Polynomial formal verification: Ensuring
  correctness under resource constraints,'' in \emph{IEEE/ACM International
  Conference on Computer-Aided Design (ICCAD)}, 2022, pp. 1--9.

\bibitem{bryant1986graph}
R.~E. Bryant, ``Graph-based algorithms for {Boolean} function manipulation,''
  \emph{IEEE Transactions on Computers}, vol. C-35, no.~8, pp. 677--691, 1986.

\bibitem{drechsler2023aigenerated}
R.~Drechsler and A.~Mahzoon, ``Towards polynomial formal verification of
  {AI}-generated arithmetic circuits,'' in \emph{International Symposium on
  Devices, Circuits and Systems (ISDCS)}, 2023, pp. 1--4.

\bibitem{drechsler2021polyadd}
R.~Drechsler, ``{PolyAdd}: Polynomial formal verification of adder circuits,''
  in \emph{IEEE International Symposium on Design and Diagnostics of Electronic
  Circuits and Systems (DDECS)}, 2021, pp. 99--104.

\bibitem{mahzoon2021fast}
A.~Mahzoon and R.~Drechsler, ``Late breaking results: Polynomial formal
  verification of fast adders,'' in \emph{ACM/IEEE Design Automation Conference
  (DAC)}, 2021, pp. 1376--1377.

\bibitem{mahzoon2021prefix}
------, ``Polynomial formal verification of prefix adders,'' in \emph{IEEE
  Asian Test Symposium (ATS)}, 2021, pp. 85--90.

\bibitem{mahzoon2024arithmetic}
------, ``Polynomial formal verification of arithmetic circuits,''
  \emph{Foundations and Trends in Electronic Design Automation}, vol.~14,
  no.~3, pp. 171--244, 2024.

\bibitem{kleinekathoefer2023float}
J.~Kleinekath{\"o}fer, A.~Mahzoon, and R.~Drechsler, ``Polynomial formal
  verification of floating point adders,'' in \emph{Design, Automation \& Test
  in Europe Conference \& Exhibition (DATE)}, 2023.

\bibitem{schnieber2022approximate}
M.~Schnieber, S.~Froehlich, and R.~Drechsler, ``Polynomial formal verification
  of approximate adders,'' in \emph{Euromicro Conference on Digital System
  Design (DSD)}, 2022.

\bibitem{schnieber2025patterns}
M.~Schnieber and R.~Drechsler, ``Automated polynomial formal verification using
  generalized binary decision diagram patterns,'' \emph{Philosophical
  Transactions of the Royal Society A}, vol. 383, p. 20230390, 2025.

\bibitem{drechsler2023nextgen}
R.~Drechsler and M.~Schnieber, ``Next-generation automatic human-readable
  proofs enabling polynomial formal verification,'' in \emph{ACM-IEEE
  International Conference on Formal Methods and Models for System Design
  (MEMOCODE)}, 2023, pp. 122--125.

\bibitem{drechsler2025readable}
R.~Drechsler, ``Towards {LLM}-based generation of human-readable proofs in
  polynomial formal verification,'' arXiv:2505.23311, 2025.

\bibitem{mueller2026llm}
L.~M{\"u}ller, K.~Qayyum, N.~Hugo, M.~Hassan, and R.~Drechsler, ``Automation of
  polynomial formal verification using large language models,'' in \emph{IEEE
  VLSI Test Symposium (VTS)}, 2026, pp. 1--5.

\bibitem{demoura2021lean4}
L.~de~Moura and S.~Ullrich, ``The {Lean 4} theorem prover and programming
  language,'' in \emph{Automated Deduction -- CADE 28}, ser. LNCS.\hskip 1em
  plus 0.5em minus 0.4em\relax Springer, 2021, pp. 625--635.

\bibitem{mathlib2020}
{The mathlib Community}, ``The {Lean} mathematical library,'' in \emph{ACM
  SIGPLAN International Conference on Certified Programs and Proofs (CPP)},
  2020, pp. 367--381.

\bibitem{brace1990efficient}
K.~S. Brace, R.~L. Rudell, and R.~E. Bryant, ``Efficient implementation of a
  {BDD} package,'' in \emph{ACM/IEEE Design Automation Conference (DAC)}, 1990,
  pp. 40--45.

\bibitem{wegener2000branching}
I.~Wegener, \emph{Branching Programs and Binary Decision Diagrams}.\hskip 1em
  plus 0.5em minus 0.4em\relax SIAM, 2000.

\bibitem{sklansky1960conditional}
J.~Sklansky, ``Conditional-sum addition logic,'' \emph{IRE Transactions on
  Electronic Computers}, vol. EC-9, no.~2, pp. 226--231, 1960.

\bibitem{kogge1973parallel}
P.~M. Kogge and H.~S. Stone, ``A parallel algorithm for the efficient solution
  of a general class of recurrence equations,'' \emph{IEEE Transactions on
  Computers}, vol. C-22, no.~8, pp. 786--793, 1973.

\bibitem{brent1982regular}
R.~P. Brent and H.~T. Kung, ``A regular layout for parallel adders,''
  \emph{IEEE Transactions on Computers}, vol. C-31, no.~3, pp. 260--264, 1982.

\bibitem{ladner1980prefix}
R.~E. Ladner and M.~J. Fischer, ``Parallel prefix computation,'' \emph{Journal
  of the ACM}, vol.~27, no.~4, pp. 831--838, 1980.

\bibitem{alpoge2026remark}
L.~Alp{\"o}ge, ``Remark,'' \url{https://alpo.ge/remark.pdf}, 2026, note
  announcing a {Lean} proof of the {Riemann} hypothesis found with {Claude},
  November 20, 2026.

\bibitem{leanfro2026riemann}
{Lean FRO} and {Mathlib Initiative}, ``Lean verification of the {Riemann}
  hypothesis,''
  \url{https://leanprover-community.github.io/blog/posts/riemann-hypothesis/},
  2026, joint statement, posted November 21, 2026.

\bibitem{verma2000coq}
K.~N. Verma, J.~Goubault-Larrecq, S.~Prasad, and S.~Arun-Kumar, ``Reflecting
  {BDDs} in {Coq},'' in \emph{Advances in Computing Science -- ASIAN 2000},
  ser. LNCS.\hskip 1em plus 0.5em minus 0.4em\relax Springer, 2000, pp.
  162--181.

\bibitem{michaelis2016robdd}
\BIBentryALTinterwordspacing
J.~Michaelis, M.~Haslbeck, P.~Lammich, and L.~Hupel, ``Algorithms for reduced
  ordered binary decision diagrams,'' Archive of Formal Proofs, 2016. [Online].
  Available: \url{https://isa-afp.org/entries/ROBDD.html}
\BIBentrySTDinterwordspacing

\bibitem{yaron2025leanbdd}
E.~S. Yaron, ``Lean binary decision diagrams,'' {MSc} thesis, ILLC, University
  of Amsterdam, 2025, {MoL-2025-09}.

\bibitem{bryant2021extended}
R.~E. Bryant and M.~J.~H. Heule, ``Generating extended resolution proofs with a
  {BDD}-based {SAT} solver,'' in \emph{Tools and Algorithms for the
  Construction and Analysis of Systems (TACAS)}, ser. LNCS.\hskip 1em plus
  0.5em minus 0.4em\relax Springer, 2021, pp. 76--93.

\bibitem{kapur1998adder}
D.~Kapur and M.~Subramaniam, ``Mechanical verification of adder circuits using
  {Rewrite Rule Laboratory},'' \emph{Formal Methods in System Design}, vol.~13,
  no.~2, pp. 127--158, 1998.

\bibitem{russinoff2019fp}
D.~M. Russinoff, \emph{Formal Verification of Floating-Point Hardware Design: A
  Mathematical Approach}.\hskip 1em plus 0.5em minus 0.4em\relax Springer,
  2019.

\bibitem{wang2014coq}
Q.~Wang, X.~Song, M.~Gu, and J.~Sun, ``Functional verification of high
  performance adders in {Coq},'' \emph{Journal of Applied Mathematics}, 2014,
  art. no. 197252.

\bibitem{lyu2026rtl2lean}
H.~Lyu \emph{et~al.}, ``{Rtl2lean}: Automated {RTL}-to-{Lean} translation with
  hierarchical theorem generation and lemma reuse,'' arXiv:2607.16855, 2026.

\bibitem{yang2026circuitprover}
Z.~Yang, W.~Fang, C.~Chen, Z.~Xie, and H.~Zhang, ``{CircuitProver}: Agentic
  {Lean 4} theorem proving with reusable circuit proof library for hardware
  verification,'' arXiv:2607.27259, 2026.

\bibitem{bai2026paper2lean}
Y.~Bai, Y.~Li, J.~Yu, and J.~Liang, ``{Paper2Lean}: Agentic autoformalization
  of mathematical research papers at scale,'' arXiv:2611.26272, 2026.

\bibitem{ilin2026sorries}
V.~Ilin and B.~Nugent, ``Sorries are not the hard part: An expert-review case
  study of a semi-autonomous formalization,'' arXiv:2606.13925, 2026.

\bibitem{sieling1993nc}
D.~Sieling and I.~Wegener, ``{NC}-algorithms for operations on binary decision
  diagrams,'' \emph{Parallel Processing Letters}, vol.~3, no.~1, pp. 3--12,
  1993.

\bibitem{somenzi2015cudd}
F.~Somenzi, ``{CUDD}: {CU} decision diagram package, release 3.0.0,''
  University of Colorado at Boulder, 2015.

\end{thebibliography}

\end{document}